# Cross-component three-body recombination near a *p*-wave Feshbach resonance in $^6Li$[*]

LIU Shaokun[1,#], PENG Shuai[1,#], REN Lijun[1], LI Jiaming[1,2,3,4,†], LUO Le[1,2,3,4,‡]

1. School of Physics and Astronomy, Sun Yat-Sen University, Zhuhai 519082, China
2. Guangdong Provincial Key Laboratory of Quantum Metrology and Sensing, Sun Yat-Sen University, Zhuhai 519082, China
3. Shenzhen Research Institute of Sun Yat-Sen University, Shenzhen 518057, China
4. State Key Laboratory of Optoelectronic Materials and Technologies, Sun Yat-Sen University, Guangzhou 510275, China

**Abstract** We report an experimental study of cross-component three-body loss in an ultracold fermionic gas of $^6Li$ near the narrow *p*-wave Feshbach resonance in the $|1\rangle$-$|1\rangle$ channel at 159 G (1 G = $10^{-4}$ T). A controllable population of atoms in the spin state $|2\rangle$ is introduced into a spin-polarized $|1\rangle$ gas to investigate the coupling between a nonresonant spin component and the resonant inelastic dynamics. In the magnetic-field range studied here, the $|2\rangle$ atoms are far detuned from the $|1\rangle$-$|2\rangle$ and $|2\rangle$-$|2\rangle$ p-wave resonances, and therefore do not directly participate in the resonant two-body scattering between two $|1\rangle$ atoms. Nevertheless, component-resolved loss spectra reveal that the $|2\rangle$ component exhibits a double-peak loss structure at the same magnetic-field positions as the dipole-split p-wave resonance peaks of the $|1\rangle$ component. This spectral correspondence is consistent with a loss process mediated by intermediate quasibound molecular states associated with the resonant $|1\rangle$-$|1\rangle$ channel. Time-resolved measurements further show that the decay of the $|2\rangle$ atoms is described by an effective $|1\rangle$-$|1\rangle$-$|2\rangle$ three-body loss term proportional to $n_1^2 n_2$, whereas models based on $|1\rangle$-$|2\rangle$ two-body loss or $|1\rangle$-$|2\rangle$-$|2\rangle$ three-body loss do not reproduce the measured dynamics. The observations are described within a cascade atom-dimer model, in which two $|1\rangle$ atoms first form a quasibound *p*-wave dimer $d_{11}$, followed by inelastic relaxation through either the $a_1$-$d_{11}$ or the $a_2$-$d_{11}$ channel. By varying the initial population ratio $N_2/N_1$, we find that the extracted loss coefficients $L_{111}$ and $L_{112}$ show opposite overall trends, while the weighted coefficient $L_{111} + 2N_2L_{112}/(3N_1)$ remains approximately unchanged within the experimental uncertainty. This behavior

# These authors contributed equally.
† **Corresponding author:** E-mail: lijiam29@mail.sysu.edu.cn
‡ **Corresponding author:** E-mail: luole5@mail.sysu.edu.cn

indicates that the nonresonant spin component mainly redistributes atom-dimer relaxation between competing decay channels, rather than substantially modifying the initial formation step of the quasibound dimer. These results provide component-resolved evidence for a cascade loss mechanism near a narrow p-wave Feshbach resonance and suggest a diagnostic tool for distinguishing atom-dimer-mediated cascade loss from direct three-body recombination.

# 1 Introduction

Feshbach resonances in ultracold Fermi gases provide a crucial platform for investigating quantum scattering and few-body and many-body correlations in strongly interacting systems[1]. Near resonance, enhanced interactions not only significantly alter the scattering properties of the system but also rapidly increase atom loss caused by three-body recombination. This process becomes a major dissipation mechanism limiting system stability and lifetime[2-4]. Because the three-body loss process directly involves short-range correlations and energy relaxation among multiple particles, its loss dynamics reflect not only the dissipative properties of the system but also carry important information about few-body correlation processes[5]. Therefore, studying the microscopic mechanisms of three-body loss has become a key issue in understanding strongly interacting ultracold atomic systems.

From a dynamical perspective, three-body loss can typically be described by two distinct physical pictures: direct three-body recombination and cascaded atom-molecule processes[6,7]. The former corresponds to an irreducible three-body scattering event where three atoms interact within the short-range interaction range and directly transition to a deeply bound molecular state. The latter involves distinct intermediate evolution steps, wherein two atoms first form a quasi-bound molecular state (dimer), which then undergoes inelastic atom-molecule collisions with a third atom to complete the final relaxation. Although both processes manifest as three-body loss in experiments, they differ fundamentally in their intermediate molecular state structures, energy relaxation pathways, and dissipation dynamics. Therefore, distinguishing between direct three-body recombination and cascaded atom-molecule dissipation processes is significant for understanding the microscopic origin of three-body loss and its impact on system stability.

However, experimentally determining these two loss pathways remains challenging. On one hand, the physical quantities directly measurable in experiments are typically limited to atom number decay or the three-body loss coefficient ($L_3$). Different loss mechanisms exhibit similar loss dynamics in these observables, making it difficult to uniquely determine the corresponding microscopic pathways based solely on overall loss strength. On the other hand, if quasi-bound molecular states exist in the system, their lifetimes are usually short and difficult to detect directly; their effects are often reflected only through indirect loss signals. Consequently, current experimental understanding of the microscopic mechanisms of three-body loss remains limited, particularly lacking experimental methods to observe intermediate molecular states and their dissipation coupling mechanisms across different collision channels.

This issue is particularly noteworthy in p-wave systems. For s-wave resonance systems, three-body recombination, Efimov physics, and atom-molecule relaxation processes have been extensively studied both experimentally and theoretically, laying an important foundation for understanding few-body dissipation mechanisms[8-11]. In contrast, p-wave scattering is influenced by centrifugal barriers, strong energy dependence, and magnetic dipole interactions[12-16], resulting in richer dynamical structures. Especially near narrow p-wave Feshbach resonances, the influence of closed-channel components and intermediate quasi-bound molecular states on system dynamics becomes more pronounced. As a result, inelastic loss processes may be tightly coupled with atom-molecule collisions and their relaxation dynamics[17].

In recent years, with improvements in magnetic field control precision and spectroscopic resolution, the double-peak splitting structure of p-wave resonances caused by magnetic dipole-dipole interactions has been clearly resolved in experiments[18-20]. This double-peak structure corresponds to quasi-bound molecular states with different orbital angular momentum projections ($m_l$), reflecting the intermediate molecular state structure within the p-wave resonance. Since these intermediate states also participate in atom loss processes, their spectral structure may be preserved in inelastic dissipation dynamics[21-25]. Building on this, recent work has further proposed that loss dynamics near narrow p-wave resonances can be effectively described by cascaded atom-molecule processes corresponding to different $m_l$ components[17]. Specifically, atoms first form intermediate quasi-bound molecular states with different $m_l$ values, followed by final relaxation through inelastic atom-molecule collisions. This picture suggests that intermediate quasi-bound molecular states not only determine the internal spectral structure of p-wave resonances but may also dominate the inelastic dissipation processes of the system. However, existing experiments mainly rely on single-component atom loss spectrum analysis. There is still a lack of direct experimental observations and dynamical constraints regarding whether these loss structures are mediated by common intermediate molecular states and how these states participate in dissipation coupling between different components.

In this context, introducing non-resonant hetero-spin atoms as probes provides a new experimental method for studying dissipation correlations in p-wave systems[26]. Because atoms in the other spin state interact weakly with the main component, they are assumed not to participate directly in the two-body p-wave resonance. Their loss behavior can serve as an independent observation channel to probe correlated loss features in the main component. If the loss processes in the system are related to intermediate quasi-bound molecular states, information about these states will not only appear in the main component loss spectrum but may also couple to the hetero-spin loss channel through inelastic atom-molecule collisions. This would result in resonance positions and dipole splitting structures in the hetero-spin loss spectrum that are consistent with those of the main component. Therefore, multi-component loss dynamics can not only reflect the overall dissipation behavior of the system but also provide new experimental criteria for studying the propagation and dissipation coupling of intermediate molecular states among different components.

Based on this, this paper investigates the loss dynamics after doping hetero-spin atoms ($|2\rangle = |F = 1/2, m_F = -1/2\rangle$) near the narrow p-wave Feshbach resonance of the lowest hyperfine state of $^6Li$ ($|1\rangle = |F = 1/2, m_F = 1/2\rangle$). Experimental results show that although hetero-spin atoms do not participate in the $|1\rangle$-$|1\rangle$ p-wave two-body scattering resonance, their loss spectrum nevertheless exhibits a doublet aligned in magnetic field with that of the main component. Further dynamical analysis indicates that the loss of hetero-spin atoms follows the three-body loss law involving two main component atoms and one hetero-spin atom. These experimental results can be consistently described within a unified cascaded atom-molecule dissipation framework, wherein two main component atoms first form a p-wave quasi-bound molecular state, which then causes hetero-spin atom loss through inelastic atom-molecule collisions. These results indicate that inelastic loss in narrow p-wave resonances not only reflects local three-body collision processes but also carries information about intermediate molecular states, manifested in the non-resonant hetero-spin channel through cross-component dissipation dynamics. This provides new experimental evidence for understanding inelastic few-body dynamics near narrow p-wave resonances and the dissipation coupling of intermediate molecular states in multi-component systems.

# 2 Experiment

The experiment begins with laser cooling and trapping of $^6Li$ atoms in a magneto-optical trap, followed by transfer to a crossed-beam optical dipole trap. This optical dipole trap consists of two laser beams with a wavelength of $1064\text{nm}$, a crossing angle of approximately $12^\circ$, and a maximum trap depth of about $5\text{mK}$. After transferring the atoms to the optical dipole trap, the ratio of atom numbers between states $|1\rangle$ and $|2\rangle$ in the atomic gas is $N_2/N_1 \approx 1/2$. To obtain a two-component gas close to spin balance for evaporative cooling, the magnetic field is moved to $320\text{G}$ (1 G = $10^{-4}$ T) and a radiofrequency field is applied to adjust the relative population between the two spin states, achieving $N_2/N_1 \approx 1$. Forced evaporative cooling is then performed by gradually reducing the depth of the optical dipole trap[27,28]. After evaporation, the atom number in each spin state is $1.2 \times 10^5$, the temperature is $0.16\mu\text{K}$, and the corresponding reduced temperature is $T/T_{\text{F}} \approx 0.5$. Here, the Fermi temperature $T_{\text{F}}$ is determined by the atom number and the trapping frequencies in the optical dipole trap. The trapping frequencies in the three directions are approximately $\omega_x = 2\pi \times 16\text{Hz}$, $\omega_y = 2\pi \times 112\text{Hz}$, and $\omega_z = 2\pi \times 113\text{Hz}$.

Atom loss measurements are conducted after evaporative cooling is complete. In the experiment, the magnetic field is first switched from $320\text{G}$ to $172\text{G}$. This magnetic field is located on the high-field side of the $|1\rangle$-$|1\rangle$ p-wave Feshbach resonance and far from the atom loss region. Under these conditions, a spin-polarized $|1\rangle$ gas and a two-component mixture of atoms in states $|1\rangle$ and $|2\rangle$ are prepared by applying or not applying a resonant light pulse for state $|2\rangle$ with a duration of $100\mu\text{s}$. When this resonant light pulse is applied, $|2\rangle$ atoms are selectively removed due to photon absorption recoil; when the light pulse is not applied, the two-component mixture is retained. Additionally, the atom number ratio $N_2/N_1$ can be controlled by adjusting the intensity of the light pulse. Since the resonant light used to clear $|2\rangle$ has a frequency detuning of 68 MHz from the transition corresponding to $|1\rangle$, the effect of this light pulse on $|1\rangle$ atoms is negligible. Meanwhile, due to the short pulse duration, the heating effect on the remaining atomic gas is also negligible.

After gas preparation, the magnetic field is further switched to the target magnetic field $B$ near $159\text{G}$ and held for time $t$, allowing inelastic collisions and atom loss to occur near the $|1\rangle$-$|1\rangle$ p-wave resonance. After the hold period, the magnetic field is quickly switched back to $172\text{G}$, the optical dipole trap is turned off, and absorption imaging is performed after $2\text{ms}$ of ballistic expansion. For the mixed gas, the atom numbers of the two spin states are measured in the same experimental gas cloud via two absorption imaging shots separated by $50\mu\text{s}$, providing very high synchronicity and signal-to-noise ratio for atom number measurements.

Since the effective magnetic field width of the $|1\rangle$-$|1\rangle$ p-wave Feshbach resonance is only tens of milligauss ($\text{mG}$), magnetic field stability is crucial for experimental measurements. In this experiment, magnetic field stability reaches the order of $0.1\text{mG}$, with both long-term drift and short-term fluctuations effectively suppressed, ensuring the reliability of high-resolution loss spectrum measurements. This paper defines the magnetic field detuning as $\Delta B = B - B_0$, where $B_0 = 159.215\text{G}$ corresponds to the resonance position of the $|m_l| = 1$ component. More detailed technical details regarding magnetic field calibration precision, scanning control methods, and data acquisition and analysis procedures can be found in Refs. [20,29,30].

## 3 Three-body cascaded model for spin-mixed gases

Our recent work[17] on the spin-polarized $|1\rangle$-$|1\rangle$ p-wave Feshbach resonance indicated that three-body loss in this system can be effectively described by cascaded atom-molecule processes, where loss dynamics are dominated by quasi-bound molecular states as intermediates. The corresponding density dynamics equations for atoms and molecules can be written as

$$\frac{\mathrm{d}n_1}{\mathrm{d}t} = \frac{2\Gamma_\mathrm{r}}{\hbar} n_\mathrm{d} - 2K_\mathrm{M} n_1^2 - K_\mathrm{AD} n_1 n_\mathrm{d}, \tag{1}$$

$$\frac{\mathrm{d}n_\mathrm{d}}{\mathrm{d}t} = -\frac{\Gamma_\mathrm{r}}{\hbar} n_\mathrm{d} + K_\mathrm{M} n_1^2 - K_\mathrm{AD} n_1 n_\mathrm{d}, \tag{2}$$

Here, $n_1$ denotes the local density of $|1\rangle$ atoms $\mathrm{a}_1$, $n_\mathrm{d}$ represents the density of quasibound molecules $\mathrm{d}_{11}$ formed by $|1\rangle$-$|1\rangle$ scattering, $\Gamma_\mathrm{r}$ is the relaxation width of the molecular state, $K_\mathrm{M}$ is the molecule formation rate, and $K_\mathrm{AD}$ indicates the atom-molecule inelastic relaxation rate between quasibound molecules and $|1\rangle$ atoms.

Under the quasi-steady-state approximation $\mathrm{d}n_\mathrm{d}/\mathrm{d}t \approx 0$, we eliminate the intermediate variable $n_\mathrm{d}$ to obtain the three-body loss form

$$L_3 = \frac{K_\mathrm{AD} K_\mathrm{M}}{\Gamma_\mathrm{r}/\hbar + K_\mathrm{AD} n_1}. \tag{3}$$

For a gas mixture containing $|2\rangle$, the $|2\rangle$ atoms do not participate in $|1\rangle$-$|1\rangle$ two-body scattering. Their primary role manifests in atom-molecule inelastic collisions involving intermediate quasibound molecular states. Consequently, the introduction of $|2\rangle$ atoms opens an additional relaxation channel for the second step of the cascade process:

$$\frac{\mathrm{d}n_1}{\mathrm{d}t} = \frac{2\Gamma_\mathrm{r}}{\hbar} n_\mathrm{d} - 2K_\mathrm{M} n_1^2 - K_\mathrm{AD} n_1 n_\mathrm{d}, \tag{4}$$

$$\frac{\mathrm{d}n_2}{\mathrm{d}t} = -K_\mathrm{AD}' n_2 n_\mathrm{d}, \tag{5}$$

$$\frac{\mathrm{d}n_\mathrm{d}}{\mathrm{d}t} = -\frac{\Gamma_\mathrm{r}}{\hbar} n_\mathrm{d} + K_\mathrm{M} n_1^2 - K_\mathrm{AD} n_1 n_\mathrm{d} - K_\mathrm{AD}' n_2 n_\mathrm{d}, \tag{6}$$

Here, $n_2$ denotes the local density of $|2\rangle$ atoms $\mathrm{a}_2$, and $K_\mathrm{AD}'$ represents the atom-molecule inelastic relaxation rate between quasibound molecules and $|2\rangle$ atoms. These processes indicate that $|2\rangle$ atoms expand the cascade from a single-channel $\mathrm{a}_1$-$\mathrm{d}_{11}$ relaxation into a multichannel competitive mechanism by introducing an additional atom-molecule relaxation channel $K_\mathrm{AD}'$. In this framework, the $|1\rangle$-$|1\rangle$-$|1\rangle$ and $|1\rangle$-$|1\rangle$- $|2\rangle$ losses are not independent processes but rather distinct relaxation branches sharing the same intermediate quasibound molecular state $\mathrm{d}_{11}$.

By eliminating $n_\mathrm{d}$ under the same quasi-steady-state approximation, we obtain the effective loss dynamics in the mixed system

$$\frac{\mathrm{d}n_1}{\mathrm{d}t} = -3L_{111}n_1^3 - 2L_{112}n_1^2n_2, \tag{7}$$

$$\frac{\mathrm{d}n_2}{\mathrm{d}t} = -L_{112}n_1^2n_2, \tag{8}$$

Here, the three-body loss coefficients for the $|1\rangle$-$|1\rangle$-$|1\rangle$ and $|1\rangle$-$|1\rangle$-$|2\rangle$ processes are given by

$$L_{111} = \frac{K_\mathrm{AD}K_\mathrm{M}}{\Gamma_\mathrm{r}/\hbar + K_\mathrm{AD}n_1 + K'_\mathrm{AD}n_2}, \tag{9}$$

$$L_{112} = \frac{K'_\mathrm{AD}K_\mathrm{M}}{\Gamma_\mathrm{r}/\hbar + K_\mathrm{AD}n_1 + K'_\mathrm{AD}n_2}. \tag{10}$$

During quantitative fitting of the experimental data, we further converted the aforementioned local density equation into an atom number equation. In the experiment, the two spin components maintained sufficient spatial overlap throughout the process and exhibited nearly identical density distributions; therefore, they shared the same effective volume $V(t)$. Here, $V(t) = \sigma_\mathrm{A}(t)\sigma_\mathrm{R}^2(t)$, which is extracted from the axial $(\sigma_\mathrm{A}(t))$ and radial $(\sigma_\mathrm{R}(t))$ cloud sizes in the absorption images[4]. For the $|1\rangle$-$|1\rangle$-$|2\rangle$ three-body loss channel, the evolution of the atom number in the $|2\rangle$ component is expressed as

$$\frac{\mathrm{d}N_2}{\mathrm{d}t} = -L_{112}\frac{N_1^2(t)N_2(t)}{(\sqrt{3}\pi)^3V^2(t)}. \tag{11}$$

Similarly, the evolution of the atom number in state $|1\rangle$ is expressed as

$$\frac{\mathrm{d}N_1}{\mathrm{d}t} = -3L_{111}\frac{N_1^3(t)}{(\sqrt{3}\pi)^3V^2(t)} - 2L_{112}\frac{N_1^2(t)N_2(t)}{(\sqrt{3}\pi)^3V^2(t)}. \tag{12}$$

To enhance fitting stability and improve the precision of extracting three-body loss coefficients, we first fit the loss curve of the $|2\rangle$ component using Eq. (11) to independently extract $L_{112}$. We then substitute this value into Eq. (12) to further fit the $|1\rangle$ component and obtain $L_{111}$. Compared with jointly fitting $L_{111}$ and $L_{112}$ as free parameters, this method effectively reduces correlations between parameters, thereby improving the stability and reliability of loss coefficient extraction.

Furthermore, when performing dynamic analysis using Eqs. (11) and (12), we interpolate the experimentally measured time-evolution data of atom number and atomic cloud size using cubic splines. These interpolated values serve as external inputs to the dynamic equations. This approach avoids the additional uncertainty associated with treating density evolution entirely as a free fitting parameter. Specifically, the introduction of the atomic gas volume $V(t)$ explicitly accounts for the influence of atomic cloud expansion and time-dependent density changes on three-body loss dynamics during inelastic loss processes. Consequently, this allows for a more accurate description of the actual dissipation behavior observed in the experiment.

Based on the aforementioned three-body cascade model for spin-mixed gases, we can predict several phenomena directly relevant to this experiment. First, since $|1\rangle$ and $|2\rangle$ share the same intermediate quasi-bound molecular state $\mathrm{d}_{11}$, their loss spectra should be strictly locked to the same resonance structure in terms of magnetic field position. They should exhibit consistent $m_l$ doublet splitting features without independent shifts in hetero-spin resonance peaks. Second, the model predicts that changes in the atomic ratio primarily adjust the relative weights of the $\mathrm{a}_1$-$\mathrm{d}_{11}$ and $\mathrm{a}_2$-$\mathrm{d}_{11}$ atom-molecule relaxation channels. This leads to anti-correlated trends in $L_{111}$ and $L_{112}$, while their weighted combination remains approximately constant. Third, regarding time evolution, the decay of the $|2\rangle$ component should strictly follow the three-body scaling law governed by $n_1^2 n_2$, excluding independent $n_2^3$ or $n_1 n_2^2$ terms. This provides a testable criterion for distinguishing between "direct three-body processes" and "cascade atom-molecule processes."

# 4 Results and Analysis

## 4.1 Observation of p-wave Doublets in Spin-Mixed Gases

We prepared a spin-mixed gas with $N_2/N_1 \approx 0.8$ and scanned the magnetic field $B$ at a fixed inelastic collision time of $t = 100\mathrm{ms}$ to measure the remaining atom number in the system. The resulting atomic loss spectrum is shown in Fig. 1(a). The red solid circles correspond to results for the spin-polarized $|1\rangle$ gas, the blue open circles represent results for $|1\rangle$ in the spin-mixed state, and the blue open squares correspond to results for $|2\rangle$ in the spin-mixed state. The loss spectra in all three cases exhibit clear doublet structures, and the positions of all loss peaks nearly coincide, as indicated by the dashed lines in the figure.

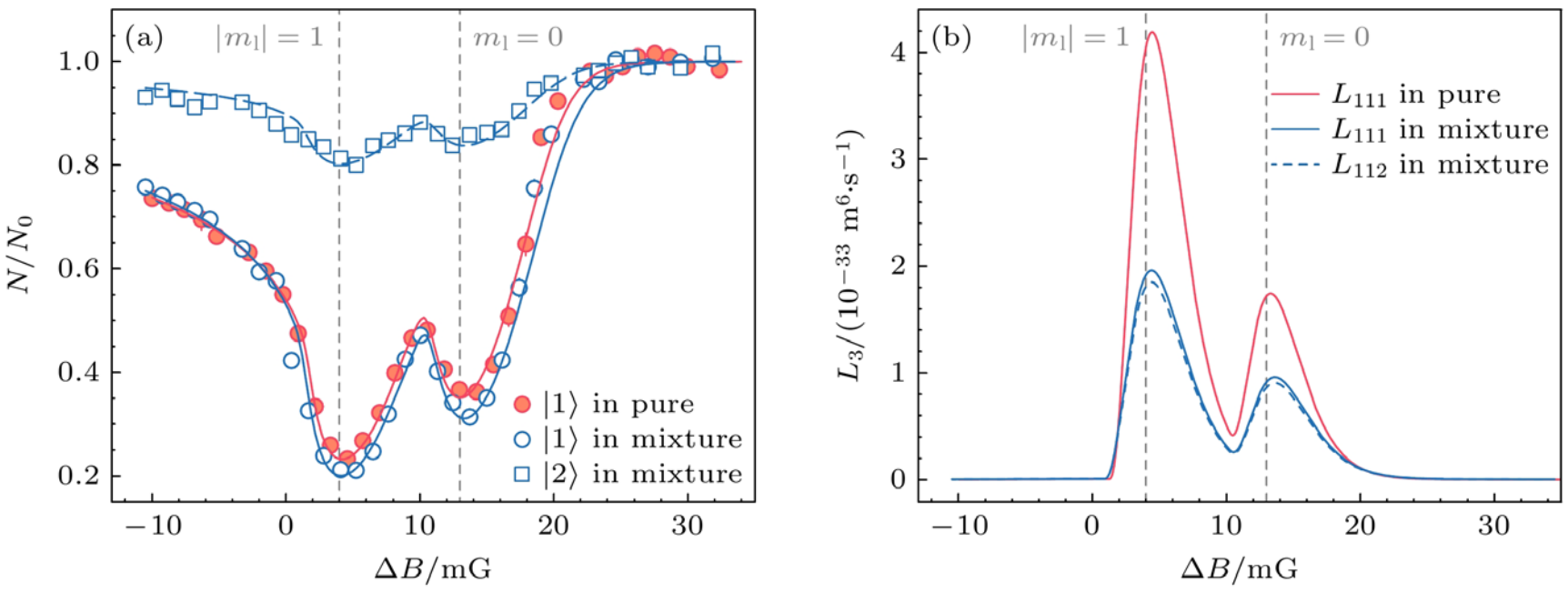

**Fig. 1** Double-peak atom-loss spectra and the corresponding three-body loss coefficients near the $|1\rangle$-$|1\rangle$ p-wave Feshbach resonance at 159 G. (a) Remaining atom fraction as a function of magnetic-field detuning $\Delta B$ after a holding time of $t = 100\text{ms}$. The red circles denote the results for the spin-polarized pure $|1\rangle$ sample, while the blue circles and blue squares represent the $|1\rangle$ and $|2\rangle$ components in the spin-mixture sample, respectively. The solid and dashed curves are fits based on Eqs. (11) and (12), showing good agreement with the experimental data. (b) Effective three-body loss coefficients $L_3$, $L_{111}$, and $L_{112}$ extracted from the fitting results in panel (a) as functions of the magnetic-field detuning $\Delta B$. The vertical dashed lines in both panels indicate the resonance positions corresponding to different $m_l$ components. The left loss peak corresponds to the $|m_l| = 1$ component, while the right peak corresponds to the $m_l = 0$ component. The fitted peak splittings for the three datasets are $8.9(1)\text{mG}$, $9.3(1)\text{mG}$, and $9.3(1)\text{mG}$, respectively.

It is important to note that the magnetic field range measured in this experiment is far from both the resonance channel of $|1\rangle$-$|2\rangle$ (approximately $185\text{G}$) and the resonance channel of $|2\rangle$-$|2\rangle$ (approximately $215\text{G}$)[31,32]. Consequently, other p-wave collision loss processes associated with the $|2\rangle$ component are negligible. It should also be noted that the ratio $N_2/N_1 = 0.8$ was selected based on a theoretical analysis of the $|2\rangle$ atom loss signals under different $N_2/N_1$ conditions, using the loss equations (11) and (12). For the $|1\rangle$-$|1\rangle$-$|2\rangle$ three-body process, the loss strength is proportional to the density factor $n_1^2 n_2$. When $N_2/N_1$ is small, the number of $|2\rangle$ atoms is low, resulting in a weak loss signal that makes it difficult to clearly resolve the resonant double-peak structure. Conversely, when $N_2/N_1$ is too large, the density of $|1\rangle$ atoms decreases. The $n_1^2$ factor then suppresses the three-body process, thereby reducing the loss signal of the $|2\rangle$ component and obscuring the resonant double-peak structure. Therefore, selecting the intermediate value of $N_2/N_1 = 0.8$ provides optimal visibility for the double-peak structure of the $|2\rangle$ component, facilitating high-resolution measurement and analysis of its resonant splitting characteristics.

Furthermore, we found that the atom loss spectrum in Figure 1(a) can be fitted with high precision using the cascade model described in Section 3 (using other numerical values regarding the resonance from Ref. [17]). This allows for the extraction of the corresponding three-body loss coefficient $L_3$, as shown in Figure 1(b). It is evident that all three-body loss rates exhibit a double-peak structure. Moreover, compared with the results for spin-polarized gases, the three-body loss rates for each component in the spin-mixed gas are generally reduced. This indicates that the introduction of $|2\rangle$ atoms leads to a redistribution of inelastic dissipation processes within the system. Specifically, the atom-molecule relaxation process originally dominated by $|1\rangle$ atoms is partially transferred to dissipation channels involving $|2\rangle$ atoms. This result aligns with the predictions of the cascade model in Section 3. It also suggests that the loss processes of different components may share the same intermediate quasi-bound molecular state, forming a unified cascade dissipation process through cross-component atom-molecule collisions.

Finally, it should be pointed out that the threshold scaling relations predicted by direct three-body recombination theory[2,33] (such as $L_3 \propto |V_{\mathrm{p}}|^{8/3}$ ) are primarily applicable to the threshold region far from resonance[17,25,34]. In contrast, this study investigates the loss dynamics near a narrow p-wave Feshbach resonance, where the quasi-bound molecular state in the closed channel significantly influences the system's dissipation processes. We attempted to analyze the experimental data using the direct three-body recombination model. However, the model failed to simultaneously describe the observed loss line shapes and their magnetic field dependence. This indicates that the direct three-body recombination picture is not applicable to the parameter regime studied in this work.

## 4.2 Analysis of Loss Dynamics in Spin-Mixed Gases

To further analyze the microscopic loss dynamics of $|1\rangle$ and $|2\rangle$ near resonance, we measured the time evolution of atom numbers in the mixed gas at three representative magnetic field detunings: $\Delta B = 0\mathrm{mG}$ (corresponding to the $|m_l| = 1$ peak), $6\mathrm{mG}$ (corresponding to the region between the two peaks), and $11\mathrm{mG}$ (corresponding to the $m_l = 0$ peak). The results are shown in Figure 2. Under these three magnetic field conditions, the loss of the $|2\rangle$ component is well described by the $|1\rangle$-$|1\rangle$-$|2\rangle$ three-body loss model, consistent with the dynamics given by Eq. (11). For comparison, we also analyzed the experimental data using the $|1\rangle$-$|2\rangle$ two-body loss model[20] and the $|1\rangle$-$|2\rangle$-$|2\rangle$ three-body loss model. Both models showed significant deviations from the experimental observations, as indicated by the black and red dashed lines in the figure. On the other hand, the loss of the $|1\rangle$ component generally follows the three-body loss law observed in spin-polarized $|1\rangle$ gases. However, in the presence of $|2\rangle$ atoms, incorporating the contribution of $|1\rangle$-$|1\rangle$-$|2\rangle$ three-body loss yields a more consistent kinetic fit to the experimental data, as shown by the blue solid lines in the figure.

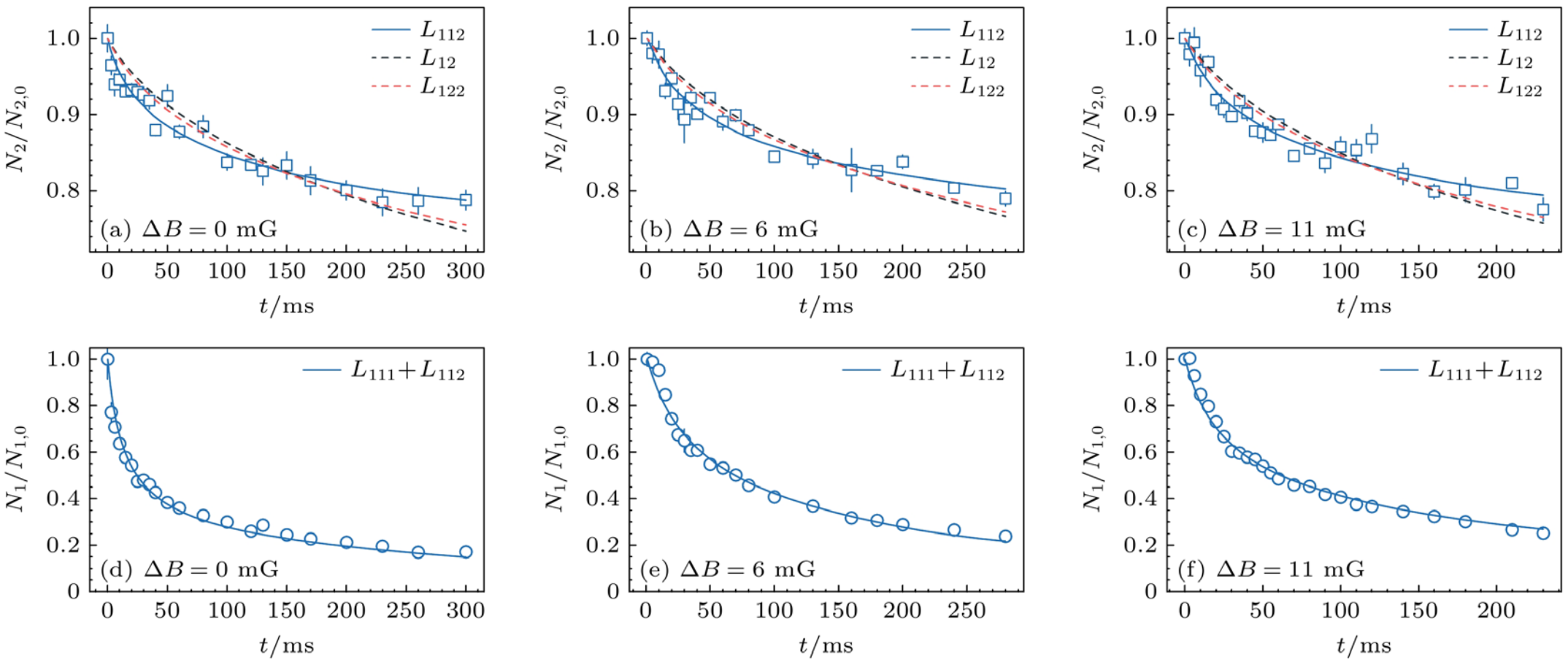

**Fig. 2** Temporal evolution of atom losses at different magnetic-field detunings $\Delta B$. (a)–(c) show the normalized atom number evolution of the $|2\rangle$ component, $N_2/N_{2,0}$, (d)–(f) show the normalized atom number evolution of the $|1\rangle$ component, $N_1/N_{1,0}$. Panels (a) and (d), (b) and (e), and (c) and (f) correspond to $\Delta B = 0\mathrm{mG}$, $6\mathrm{mG}$, and $11\mathrm{mG}$, respectively, corresponding to the $|m_l| = 1$ resonance peak, the region between the two resonance peaks, and the $m_l = 0$ resonance peak. The different curves represent theoretical fits including only the $|1\rangle$-$|2\rangle$ two-body loss, the $|1\rangle$-$|2\rangle$-$|2\rangle$ three-body loss, and the $|1\rangle$-$|1\rangle$-$|2\rangle$ three-body loss processes, respectively.

The above results indicate that the primary loss mechanism for $|2\rangle$ atoms originates from the $|1\rangle$-$|1\rangle$-$|2\rangle$ three-body process. Within the framework of cascaded atom-molecule dynamics, this process can be understood as follows: two $|1\rangle$ atoms first form a quasi-bound molecular state $\mathrm{d}_{11}$ near the p-wave resonance. Subsequently, this molecule undergoes an $\mathrm{a}_2$-$\mathrm{d}_{11}$ atom-molecule inelastic collision with a $|2\rangle$ atom, leading to the loss of $|2\rangle$ atoms. In contrast, losses in the spin-polarized $|1\rangle$ gas are dominated by the $\mathrm{a}_1$-$\mathrm{d}_{11}$ atom-molecule relaxation channel. These findings not only align well with the predictions of the cascade model in Section 3 but also demonstrate that intermediate quasi-bound molecular states participate not only in the inelastic loss processes of the resonant component but also couple to non-resonant hetero-spin channels via atom-molecule collisions. This establishes cross-component dissipative correlations in multi-component systems.

## 4.3 Quantitative Analysis of Loss Strength Relationships

To further investigate the influence of the hetero-spin doping ratio on three-body loss dynamics, we measured the three-body loss coefficients at the position of maximum loss for the $m_l = 0$ resonance branch under varying initial atom number ratios $N_2/N_1$. The results are presented in Figure 3. We selected this branch to avoid additional losses caused by crossing the $m_l = 0$ resonance before reaching the $|m_l| = 1$ branch, thereby allowing a more direct comparison of the impact of the hetero-spin doping ratio on loss dynamics. It is worth noting that in this experiment, different hetero-spin atom ratios were prepared primarily by adjusting the number of $|2\rangle$ atoms, while the initial number of $|1\rangle$ atoms remained essentially constant. Consequently, the atomic density of $|1\rangle$ varied minimally across different experimental conditions, facilitating a direct comparison of the effects of different hetero-spin atom ratios on loss dynamics.

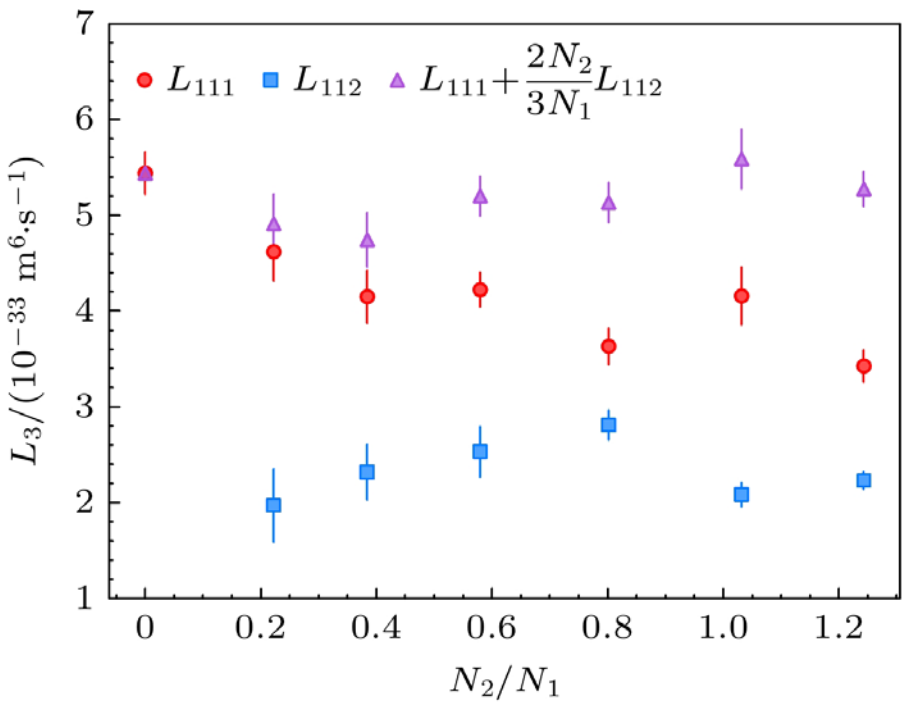

**Fig. 3** Evolution of the effective three-body loss coefficients with population ratio $N_2/N_1$. All data were taken at the loss maximum of the $m_l = 0$ resonance branch. Red circles and blue squares denote $L_{111}$ and $L_{112}$, respectively, purple triangles denote the combination $L_{111} + 2N_2L_{112}/(3N_1)$.

In Figure 3, the red circles and blue squares correspond to the three-body loss coefficients $L_{111}$ and $L_{112}$ for the $|1\rangle$-$|1\rangle$-$|1\rangle$ and $|1\rangle$-$|1\rangle$-$|2\rangle$ channels, respectively. The purple triangles represent the effective three-body loss rate of the $|1\rangle$ component in the mixed gas, which is obtained as a weighted combination of the two loss contributions in Eq. (12), namely

$$L_{\text{total}} = L_{111} + \frac{2N_2}{3N_1}L_{112}, \tag{13}$$

Here, the weighting factor $2N_2/(3N_1)$ reflects the actual contribution of each $|1\rangle$-$|1\rangle$-$|2\rangle$ three-body process to the loss of the $|1\rangle$ component. Each $|1\rangle$-$|1\rangle$-$|2\rangle$ three-body recombination event results in the loss of two $|1\rangle$ atoms, whereas the $|1\rangle$-$|1\rangle$-$|1\rangle$ process corresponds to the loss of three $|1\rangle$ atoms. Therefore, $L_{\text{total}}$ can be understood as the total effective three-body loss strength acting on the $|1\rangle$ component in the mixed system.

Experimental results indicate that as the ratio of hetero-spin atoms $N_2/N_1$ increases, $L_{111}$ decreases, while $L_{112}$ correspondingly increases. This trend suggests that an increase in the number of hetero-spin atoms raises the probability of atom-molecule inelastic collisions between the intermediate quasi-bound molecular state $\mathrm{d}_{11}$ and $|2\rangle$ atoms. Consequently, the $\mathrm{a}_2$-$\mathrm{d}_{11}$ relaxation channel is enhanced, while the relative contribution of the $\mathrm{a}_1$-$\mathrm{d}_{11}$ channel is suppressed.

More importantly, the effective three-body loss rate $L_{\text{total}}$ for the $|1\rangle$ component remains essentially constant within experimental error across different hetero-spin atom ratios. This result indicates that the overall rate of forming the intermediate quasi-bound molecular state $d_{11}$ via the $|1\rangle$-$|1\rangle$ resonance remains approximately stable under current experimental conditions. Changes in component ratios primarily manifest as a redistribution among subsequent atom-molecule relaxation channels. In other words, the introduction of hetero-spin atoms does not significantly alter the formation process of the intermediate correlated state but rather changes the branching ratios of its subsequent dissipation pathways. This finding further supports the cascaded atom-molecule dissipation picture centered on the intermediate quasi-bound molecular state. It demonstrates that inelastic loss processes among different components share the same intermediate molecular state and involve competitive atom-molecule dissipation coupling mechanisms.

# 5 Conclusion

This study experimentally investigated the inelastic loss dynamics of $^6Li$ near the $|1\rangle$-$|1\rangle$ p-wave Feshbach resonance with the addition of hetero-spin atoms. We observed that in a mixed system containing $|2\rangle$ atoms, the loss spectrum of the hetero-spin component also exhibits a loss doublet aligned in magnetic field with the $|1\rangle$-$|1\rangle$ resonance. The peak positions and splitting magnitudes remain consistent with those of the main component. By analyzing the time evolution of atom numbers at different magnetic field detunings, we found that the loss of the hetero-spin component is consistently described by the $|1\rangle$-$|1\rangle$-$|2\rangle$ three-body loss model. Within the framework of the cascaded atom-molecule dissipation picture, this process can be understood as follows: two $|1\rangle$ atoms first form a p-wave quasi-bound molecular state $d_{11}$, which then undergoes an atom-molecule inelastic collision with a $|2\rangle$ atom and relaxes to a deeply bound state. By studying three-body loss dynamics under different hetero-spin doping ratios, we found that changes in the three-body loss rates $L_{111}$ and $L_{112}$ primarily reflect a redistribution of relative weights among different atom-molecule relaxation channels, while the weighted combination remains essentially constant within experimental error. Meanwhile, no additional resonance enhancement structures or significant deviations from the model were observed in these experiments. This may indicate the absence of stronger additional resonant coupling processes between $d_{11}$ and $a_2$[35-37], with their interaction mainly manifested as non-resonant atom-molecule relaxation.

By introducing a nonresonant impurity component into a spin-polarized gas near a p-wave resonance, we use the cross-component response to probe how intermediate quasibound molecular states participate in dissipation. This approach provides new experimental constraints for the long-standing question of whether "intermediate states truly participate in dynamics" in complex few-body systems. Particularly in p-wave resonances, the complex closed-channel structure, short molecular state lifetimes, and strongly coupled loss channels make it difficult for traditional single-component loss measurements to distinguish different microscopic pathways. Multi-component doping provides additional dynamic degrees of freedom, thereby significantly enhancing the ability to discriminate cascaded processes.

The "non-resonant impurity probe" method proposed in this paper is broadly applicable. In principle, as long as the auxiliary component does not participate in the formation of the target resonance, can undergo observable atom-molecule inelastic collisions with the intermediate quasi-bound molecular state, and can be detected independently, this method and concept can be extended to higher-order partial wave resonance systems[38-42], strong dipolar interaction systems[43-47], and studies of pairing dynamics in Fermi gases[48-52]. It can be used to examine the role of intermediate molecular states in the formation of many-body correlations. It can also be applied to study non-equilibrium energy transfer mechanisms between different internal states, providing experimental input for constructing more refined few-body dissipation theoretical models[53,54]. Furthermore, this method provides a new "component-resolved criterion" for distinguishing direct three-body recombination from cascaded atom-molecule processes. It offers valuable insights for understanding inelastic stability issues in strongly interacting cold atoms, nuclear physics[55], and other strongly interacting systems.

## Acknowledgments

We thank Sijia Peng for assistance with experimental data acquisition.

**Funds:** Project supported by the National Natural Science Foundation of China (Grant Nos. 12174458, 12574302) and the Fundamental Research Fund for the Central Universities, China (Grant Nos. 23lgbj020, 24xkjc015).